\documentclass{article}
\usepackage{graphicx} 
\usepackage[unicode]{hyperref}
\usepackage{amsmath,amssymb}
\usepackage{xcolor}

\title{Energy-Loss Mechanisms and Sensitivity of Polymeric Nuclear Track Detectors to Magnetic Monopoles}
\author{Maurizio Spurio\\
\small\itshape Dipartimento di Fisica e Astronomia, Universit\`{a} di Bologna and INFN\\
\small\itshape Viale Berti Pichat 6/2, 40127 Bologna, Italy}

\begin{document}

\maketitle

\begin{abstract}
Isolated magnetic charges are unavailable for direct experimental calibration, and magnetic monopole energy deposition and latent-track formation in solid-state nuclear track detectors are evaluated via restricted energy loss models, electromagnetic duality, and analogies with electrically charged particles. 
This review examines energy-loss mechanisms across velocity $\beta = v/c$: close and distant interactions driving excitation and ionization of atomic electrons at high velocity, Fermi-gas and eddy-current formulations at intermediate-to-low $\beta$, nuclear stopping ($S_n$) modeled through screened Coulomb potentials for conventional ions, and semiclassical diamagnetic monopole--atom interactions at $\beta \lesssim 10^{-3}$. 
Experimental evidence on the effectiveness of $S_n$ relative to electronic stopping ($S_e$) in track formation is reviewed alongside low-velocity heavy-ion calibrations. 
Existing flux limits from nuclear track detector arrays at sea level, underground, and at high altitude are also surveyed, highlighting how overburden absorption, solid-angle acceptance, and background-driven etching thresholds shape experimental sensitivity.
Finally, the resulting detection velocity windows and experimental constraints are summarized, while noting that theoretical uncertainties remain substantial, relying largely on models formulated four decades ago that would benefit from a modern theoretical revision using contemporary computational techniques.
\end{abstract}

\section{Introduction\label{sec:intro}}
Magnetic monopole studies represent a rich interdisciplinary frontier connecting high-energy physics, astrophysics, and early-Universe cosmology \cite{Giacomelli1984,Patrizii2015,Mavromatos2020}. 
Originally formulated within quantum mechanics by Dirac, isolated magnetic charges have long been sought at successive generations of accelerators, including the Large Hadron Collider \cite{MoMAPP2026,ATLAS2023}.
Beyond collider energies, Grand Unified Theories naturally predict supermassive magnetic monopoles ($\sim 10^{16}\text{--}10^{17}\text{ GeV}/c^2$), whereas subsequent symmetry-breaking phase transitions in the early Universe can give rise to intermediate-mass monopoles (IMMs, in the $10^{5}\text{--}10^{12}\text{ GeV}/c^2$ range), which are light enough to be accelerated by galactic magnetic fields to relativistic or semi-relativistic velocities \cite{Mitsou2026}. 
Searching for both supermassive and intermediate-mass relic monopoles in cosmic rays \cite{Burdin2014} therefore requires detection techniques capable of covering an exceptionally wide spectrum of masses and velocities, from Earth's escape velocity ($\beta =3.7\times 10^{-5}$) up to $\beta \simeq 1$.

Passive solid-state nuclear track detectors (NTDs)---most notably CR-39 ($\mathrm{C}_{12}\mathrm{H}_{18}\mathrm{O}_7$) and bisphenol A polycarbonates such as Lexan and Makrofol---are uniquely suited to this task.
They are composed of thin polymer foils whose molecular chains undergo localized scission along the trajectory of particles ionizing above a characteristic threshold; upon chemical etching, these latent damage trails develop into micrometer-scale conical pits observable under an optical microscope. 
Devoid of active electronics, NTD arrays can be calibrated with heavy-ion beams and deployed reliably over large areas and long exposure times in diverse environments, as demonstrated in major cosmic-ray searches such as Ohya \cite{Orito1991}, MACRO \cite{Ambrosio2002}, and SLIM \cite{Balestra2008}, and further pursued by new large-surface proposals such as MANDATE in Tibet \cite{MANDATE2026,Gould2025}.

Because isolated magnetic charges are unavailable for direct calibration, interpreting the response of NTDs across all accessible velocities relies critically on theoretical models of monopole energy loss in matter. 
The remainder of this review is organized as follows. 
Section~\ref{sec:trform} introduces latent-track formation in polymers, the Restricted Energy Loss (REL) concept, and the velocity regimes governing electronic ($S_e$) and nuclear ($S_n$) stopping. 
{Section~\ref{sec:trform2} describes how REL and detector sensitivity are calibrated experimentally and parameterized in terms of the reduced etch rate.}
Sections~\ref{sec:bethe} and~\ref{sec:fegas} discuss electronic energy loss via individual electron collisions and via free/degenerate Fermi-gas models, which includes eddy-current formulations in the case of magnetic monopoles. 
Section~\ref{sec:nuclear} reviews nuclear stopping for conventional ions via an universal screened Coulomb potential and examines experimental calibrations testing the effectiveness of $S_n$ relative to $S_e$ in forming etchable tracks. 
Section~\ref{sec:diamag} addresses monopole--atom interactions at $\beta \lesssim 10^{-3}$ through diamagnetic models. 
Section~\ref{sec:limits} summarizes existing flux limits on magnetic monopoles obtained with NTD arrays at sea level, underground, and at high altitude. 
Section~\ref{sec:conc} presents the conclusions and outlooks.

\section{Response of NTDs to Energy Losses \label{sec:trform}}
Ionizing radiation passing through a dielectric solid leaves a trail of damage---known as a \textit{latent image} or \textit{latent track}---forming a chemically reactive region that can be enhanced by chemical etching.
The latent image consists of atomic or molecular defects concentrated within a few nanometers of the particle trajectory.
In polymers, the latent track arises from the scission of long-chain molecules following the relaxation (or de-excitation) of excited electrons, which can require only a few~$\text{eV}$ of transferred energy.
Chain scission yields shorter molecular fragments with increased chemical reactivity.

The principle of solid-state nuclear track detectors has been summarized in \cite{Fleischer1975} and among them, CR-39---poly(allyl diglycol carbonate) with composition $\text{C}_{12}\text{H}_{18}\text{O}_{7}$---has been widely used in experimental searches for magnetic monopoles \cite{Orito1991,Ambrosio2002,Balestra2008}.
Other commonly used polymers include Lexan and Makrofol.
From a chemical standpoint, there is no fundamental difference: both are trade names for bisphenol~A polycarbonate, an amorphous thermoplastic polymer with formula $\text{C}_{16}\text{H}_{14}\text{O}_3$.
The differences lie in the manufacturer, the marketed form, and---in the specific case of NTDs---the additives and manufacturing processes, which affect detector sensitivity and response to chemical etching.

In the convention adopted for the energy-loss mechanisms of projectile nuclei, \textbf{electronic stopping} $S_e$ refers to the energy lost in collisions with electrons in the medium that lead to atomic excitation or ionization. This mechanism is primarily responsible for the energy loss of particles with $\beta > 10^{-3}$. 
At high energies ($\beta = v/c > 0.1$), an NTD is sensitive to a specific portion of the energy loss, namely, the restricted energy loss (REL) \cite{Fleischer1975} resulting from electronic stopping power that is effective in forming a latent track.
To parameterize the energy loss due to collisions with individual electrons, two approximations exist.
$i)$ The formulation developed by Bohr, Bethe, and Bloch, which relies on approximations valid for $\beta \gg \alpha$ ($\alpha$ being the fine-structure constant); see Sec.~\ref{sec:bethe}. 
For $\beta > 0.1$ and nuclear projectiles ranging from H to Fe, the model predicts the stopping power (i.e., energy loss per unit path length) to better than $1\%$.
$ii)$ The low-velocity extension ($\beta < 0.01$) formulated by Lindhard \cite{Lindhard}, which approximates the absorbing medium as a degenerate Fermi gas of non-interacting electrons, has proved highly successful; see Sec.~\ref{sec:fegas}. 

In \textbf{nuclear stopping} $S_n$, energy is lost through Coulomb collisions with the nuclei of the medium (see Sec.~\ref{sec:nuclear}); for proton energies below several hundred electron volts, nuclear stopping dominates.
Despite its name, this process does not involve strong nuclear interactions in the strict sense: it is a screened Coulomb elastic scattering process between the incident particle and the target atom as a whole (nucleus and screening electron cloud).
This becomes the dominant energy-loss mechanism for nuclei with $\beta \lesssim 10^{-3}$.

Differently from nuclei, the interaction of a magnetic monopole with matter at $\beta \lesssim 10^{-3}$ is governed by the \textbf{diamagnetic interaction}, which describes the electrodynamic and quantum-mechanical response of the electron cloud of a neutral atom immersed in the strong magnetic field generated by the isolated magnetic charge (see Sec.~\ref{sec:diamag}).
At a fundamental level, whereas the dominant interaction between a magnetic charge and an atom at higher velocities involves electronic ionization and excitation---driven by the effective electric field induced by the monopole's motion---the diamagnetic interaction represents the conservative, magnetic polarization response of the atomic system.
The repulsive diamagnetic force acts on the bound electrons as a whole and, through their coupling to the nucleus, transfers momentum to the individual atom, producing an elastic recoil analogous---in terms of kinematic energy transfer to target atoms---to the \textit{nuclear stopping} $S_n$ caused by conventional ions.

While the $\mathrm{REL}$ strictly represents the fraction of the electronic stopping power $S_{\mathrm{e}}$ deposited locally around the particle trajectory, nuclear stopping mechanisms $S_{\mathrm{n}}$ also produce damage confined within the latent-track core of an NTD.
For this reason, their contribution is often---albeit somewhat improperly---grouped into an effective $\mathrm{REL}$, following procedures that will be discussed later in this paper.

\begin{figure}[htb]
  \centering
  \includegraphics[width=0.85\textwidth]{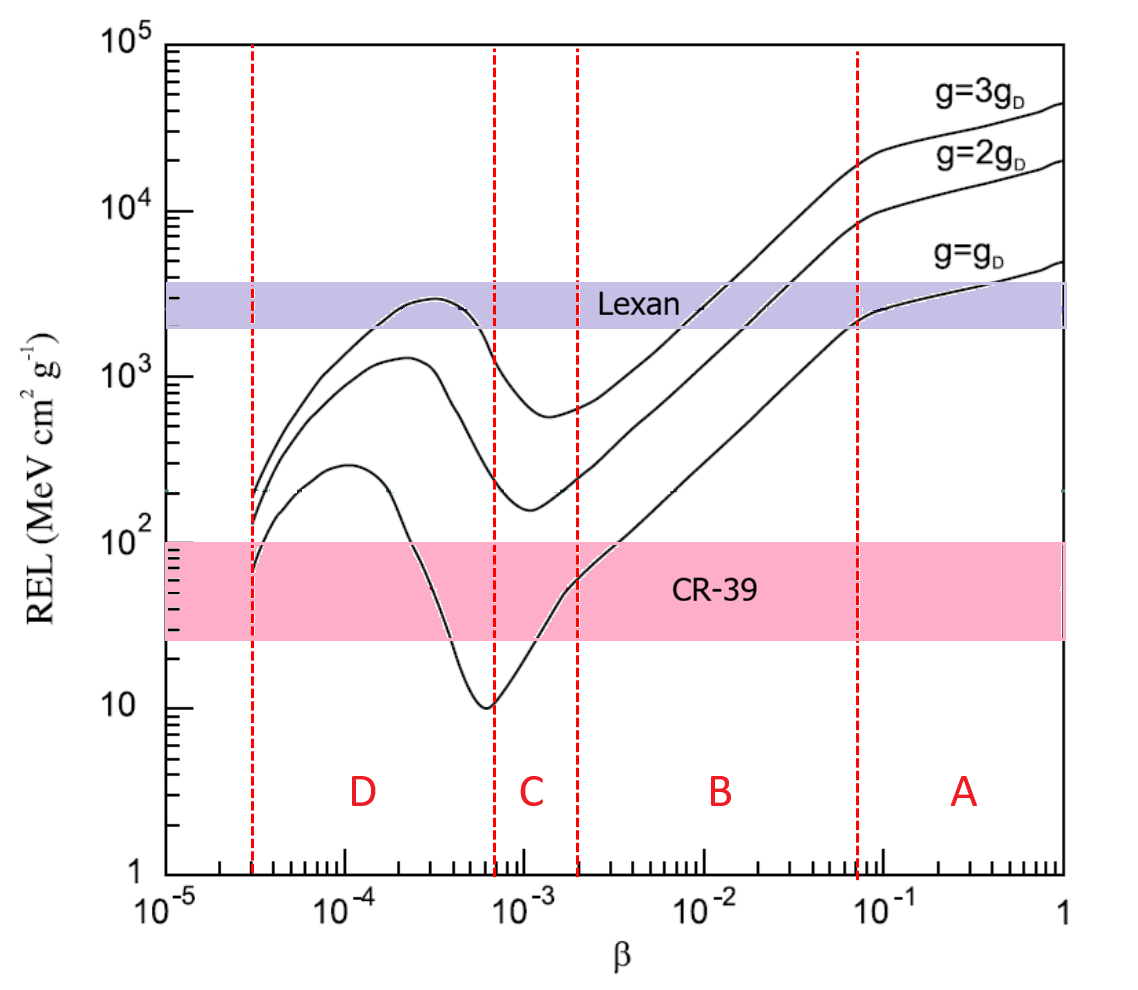}
  \caption{\small Restricted energy loss (REL) in CR-39 vs.\ $\beta$ for magnetic monopoles with charges $g = g_D, 2g_D, 3g_D$. The mechanisms that produce the curves in the regions denoted as $A$, $B$, $C$, and $D$ are described in the text. The horizontal shaded regions correspond to the intervals in which different kinds of CR-39 and Lexan normally start to be sensitive. Adapted from \cite{Derkaoui1999}.}
  \label{fig:REL}
\end{figure}

Figure~\ref{fig:REL} shows the REL as a function of the magnetic monopole velocity $\beta$ as reported in \cite{Derkaoui1999} for magnetic charges $g = g_D, 2g_D, 3g_D$, where $g_D = \hbar c/(2e)$ is the Dirac magnetic charge.
It is worth noting that the lines for the three magnetic charges in the figure are nearly indistinguishable from those first reported in \cite{Ogura1989} and used to derive the limits in the search described in \cite{Orito1991}.

\section{Measuring REL in Nuclear Track Detectors\label{sec:trform2}}

The sensitivity and response of nuclear track detectors are characterized through ion-irradiation experiments spanning a wide range of atomic numbers ($Z$) and velocities ($\beta$). In particular, an efficient calibration is achieved by exposing NTD stacks behind a target bombarded with relativistic heavy ions, where projectile fragmentation generates nuclear fragments of different charges that are identified from the features of their conical etch pits (see, for example,~\cite{Balestra2007,Kalliokoski2025}).

The localized radiation damage---the latent track---is characterized by broken chemical bonds that are preferentially attacked by the etchant compared with the undamaged bulk polymer \cite{Durrani1987}. 
Subsequent chemical etching develops conical pits (etch cones) along the latent track from both surfaces of the sheet, with half-opening angle given by \cite{Doke1988}
\begin{equation}\label{eq:p}
\sin\theta_{\mathrm{c}} = \frac{v_{\mathrm{B}}}{v_{\mathrm{T}}} = \frac{1}{p},
\end{equation}
where $v_{\mathrm{B}}$ is the bulk etch rate, $v_{\mathrm{T}}$ is the etch rate along the track, and the \textit{reduced etch rate} $p = v_{\mathrm{T}}/v_{\mathrm{B}}$ increases monotonically with the REL deposited near the trajectory, while also depending on the polymer properties and etching conditions. 
To suppress random background holes, genuine track candidates are selected by requiring coincidences across multiple detector layers.
\begin{figure}[htb]
    \centering
    \includegraphics[width=0.75\linewidth]{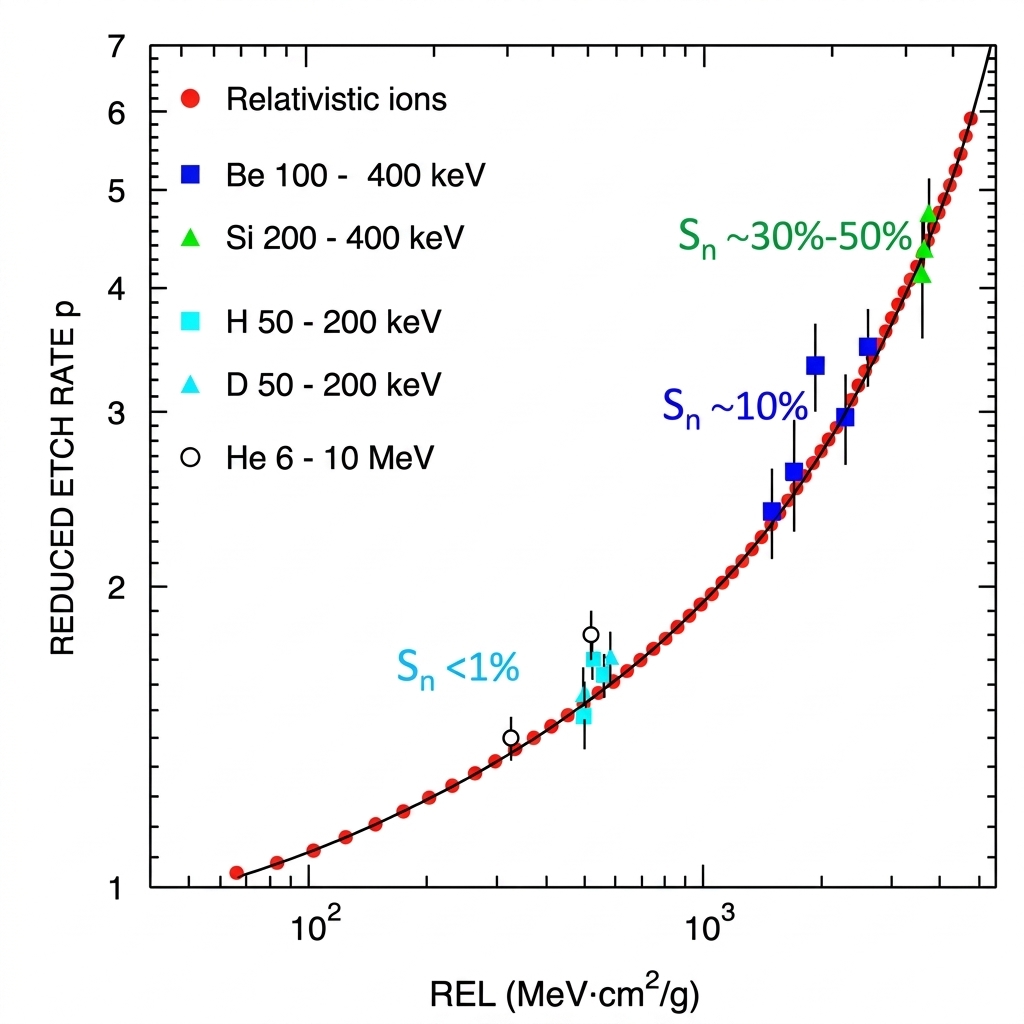}
    \caption{Measured reduced etch rate $p$ versus REL for Intercast CR-39  exposed to relativistic and low-energy ion beams. Data points show experimental measurements, and the solid curve is the best fit to the red points ($8 < Z < 68$) from relativistic ions. Adapted from \cite{Cecchini1996}.}
    \label{fig:BoCali}
\end{figure}

Figure~\ref{fig:BoCali} shows the reduced etch rate $p$ versus REL \cite{Cecchini1996} deduced from the measurement of the geometrical track parameters in one particular CR-39 type (namely, the one produced by Intercast and used in MACRO and SLIM experiments) exposed to relativistic and low-energy ion beams. The red points show experimental results obtained with relativistic ions, and the solid curve is the best fit ($8 < Z < 68$).
The other data points were produced with non-relativistic ions and the agreement with the REL model will be discussed in Sect.~\ref{sec:nuclear}.

Operationally, the \textit{etched-track sensitivity} of a solid detector is characterized by the minimum value $(Z/\beta)_{\min}$ required for a fast nuclear particle to produce an etchable track.
In the region where accelerated charged particles can be used, the REL depends on the primary ionization rate and scales as $(Z/\beta)^2$ times a factor that varies only logarithmically with $\beta$. 
Depending on plasticizer additives and chemical etching conditions, CR-39 becomes sensitive above $\text{REL} \simeq 25\text{--}100~\text{MeV}\,\text{cm}^2\,\text{g}^{-1}$ (corresponding to $(Z/\beta)_{\min} \simeq 5\text{--}12$ for relativistic ions), whereas for Lexan/Makrofol the threshold lies at $\text{REL} \simeq 2000\text{--}3500~\text{MeV}\,\text{cm}^2\,\text{g}^{-1}$ (or $(Z/\beta)_{\min} \simeq 50\text{--}60$). These sensitivity bands are shown as shaded regions in Fig.~\ref{fig:REL}.
Higher effective thresholds (up to $\sim 200\text{--}250~\text{MeV}\,\text{cm}^2\,\text{g}^{-1}$ in CR-39) occur when additives such as ethyl alcohol are introduced into standard etching solutions to suppress background tracks and improve sheet transparency, as discussed in Sec.~\ref{sec:limits}.

\section{Interactions with Individual Electrons\label{sec:bethe}}

It is well known that it is much simpler to calculate the stopping power for protons and heavier nuclei with velocities $v = \beta c$ much larger than typical orbital electron velocities, $\alpha c$.
The collisions considered are between the projectile and the absorber material's electrons. In the so-called \textit{close collisions}, the energy transfers are so large that the electrons can be regarded as free, and straightforward application of two-body kinematics with the appropriate scattering cross section yields the stopping power.
In the case of the so-called \textit{distant collisions}, the excitation of an atom is treated as a perturbation induced by the Coulomb field of the moving charged particle or by the electric field induced by the monopole motion.

For a monopole with $\beta > 0.1$ and GUT mass (region $A$ of Fig.~\ref{fig:REL}), the stopping power in a nonconducting material was reliably calculated in the late 1970s. The formulas presented in \cite{Ahlen1976,Ahlen1978}, which account for both close- and distant-collision effects, remain valid down to $\beta \sim 0.04$.
The estimated absolute accuracy was quoted to be within $\pm 3\%$ for $\beta > 0.2$ and $\gamma \le 100$.

In the relativistic regime, the REL in NTDs is obtained by excluding energy transfers that result in $\delta$-ray production and thus in energy deposited far from the particle trajectory. In the stopping-power parameterization, this cutoff is implemented through a minimum impact parameter, $b_{\min} \propto 1/\sqrt{\omega_0}$, below which $\delta$-rays (electrons with kinetic energy exceeding $\omega_0$) are produced.
The other material-dependent parameters in the stopping power equation are the electron number density $N_e$ and the mean ionization potential $I$.
From empirical fits to accelerator data, the cutoff energy is taken to be $\omega_0 = 350~\text{eV}$ in Lexan \cite{Ahlen1976} and $\omega_0 = 200~\text{eV}$ in CR-39 \cite{Derkaoui1999,Ogura1989}, whereas $I \simeq 73~\text{eV}$ is similar for polymeric NTDs.
Roughly, the REL amounts to $50\%$ of the total energy loss for $\beta > 0.1$ (see Fig.~1 of \cite{Ahlen1976}).
In this velocity interval, the rise with $\beta$ is logarithmic.

For $\beta \lesssim 0.1$, the approximations used in the computation are no longer valid, as clearly discussed in \cite{Ahlen1983}.

\section{Interaction with a Fermi Gas of Electrons\label{sec:fegas}}

\subsection{Stopping Power for Electric Charges}

\begin{figure}[htb]
    \centering
    \includegraphics[width=0.95\linewidth]{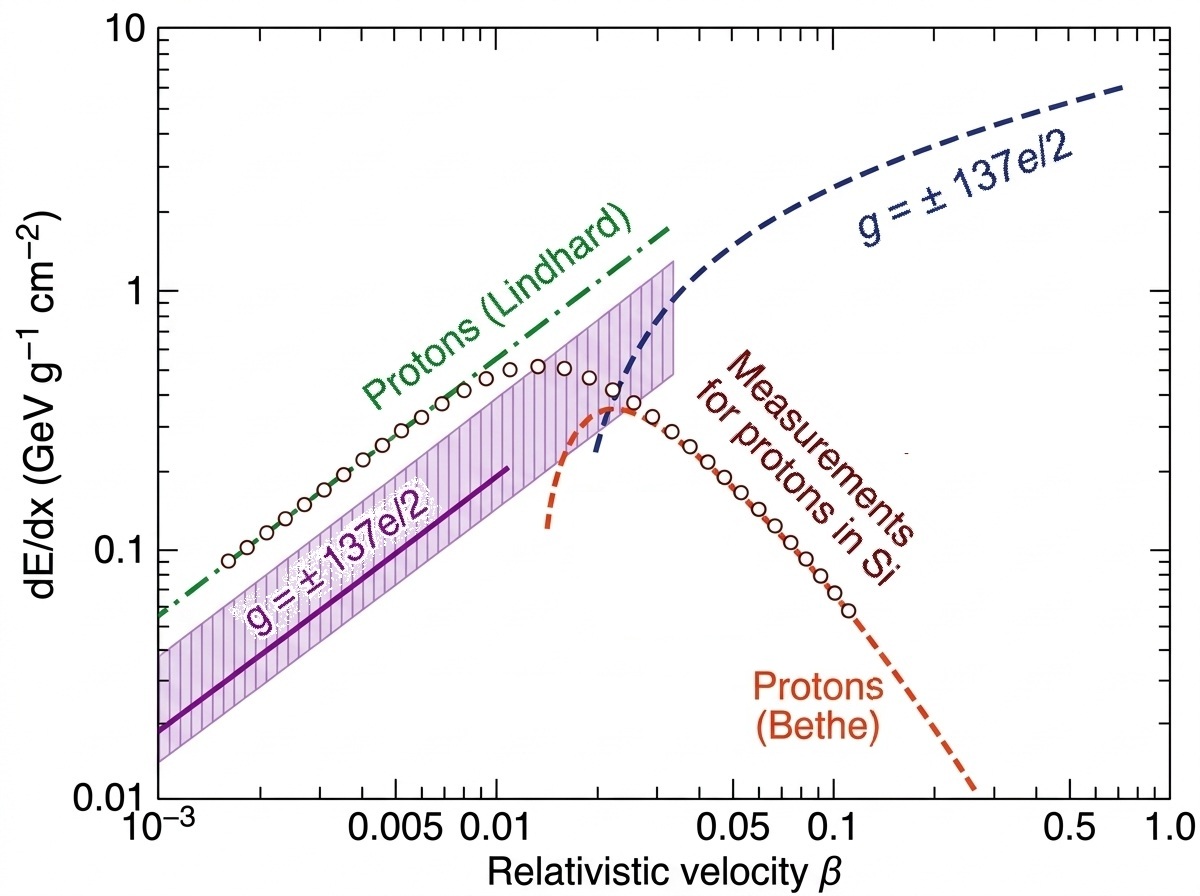}
    \caption{Stopping-power calculations as a function of $\beta$ in silicon for protons and for magnetic monopoles with $g = g_D$. Dashed lines indicate extrapolations of the various theoretical models into regions of questionable validity. Open circles represent averaged experimental measurements of the proton stopping power. The electronic energy loss calculated using the Bethe approximation alone fails to describe the data for $\beta \lesssim 0.03$. The shaded region indicates the estimated uncertainty range for the slow-monopole stopping power. Adapted from Fig.~3 of \cite{AK1982}.}
    \label{fig:AK}
\end{figure}

Approximations for the electronic stopping $S_e$ valid at $v \gg \alpha c$ begin to break down---depending on the projectile and stopping medium---in the range $0.02 \lesssim \beta \lesssim 0.1$.
Figure~\ref{fig:AK} from \cite{AK1982} illustrates energy-loss calculations versus $\beta$ for electric charges (\textit{protons}) and magnetic charges ($g$).
The high-velocity Bethe--Bloch formula fails prematurely for $\beta \lesssim 0.03$ and cannot reproduce data below the Bragg peak ($\beta \simeq 0.02$), where projectile interactions with electrons in the medium require a different treatment.

As described by Ahlen and Kinoshita in \cite{AK1982} (and references therein), to extend stopping-power calculations to $\beta \lesssim 10^{-2}$, the medium is modeled as a degenerate free-electron gas.
Assuming single-atom collisions, the Thomas--Fermi model treats electrons in metals and in heavy target atoms ($Z_2 > 10$) as a locally uniform Fermi gas, applying binary-encounter kinematics only to transitions into unoccupied states above the local Fermi sphere. This approximation holds when the maximum energy transfer, $2 m_e v (v + v_F)$, exceeds typical atomic level spacings (roughly $v > 3 \times 10^{-4}\,c$ for a spacing of $\approx 2~\text{eV}$ and $v_F = \alpha c$).

Although seemingly classical, this formulation---exemplified by the Fermi--Teller calculation---is essentially equivalent to the plane-wave Born approximation and the first-Born impact-parameter method. This underlying perturbative structure explains its close agreement with dielectric and magnetic response models of the electron gas. Consequently, for projectiles of charge $Z_1$ at low velocities ($v \ll v_F$), both the Fermi--Teller and Lindhard approaches predict an electronic stopping power proportional to $Z_1^2 \beta$, in agreement with experimental data (see, e.g., protons in silicon in Fig.~\ref{fig:AK}).

\subsection{Stopping Power for Magnetic Monopoles}

Extending Lindhard's formalism, Ahlen and Kinoshita  evaluated the stopping power of magnetic monopoles in Fermi gases via the retarding magnetic field $\mathbf{H}$ generated by eddy currents, obtaining a velocity-proportional energy loss
\begin{equation}
\left(\frac{\mathrm{d}E}{\mathrm{d}x}\right)_m \propto \frac{g^2 e^2 N v}{m_e c^2 v_F} \left[\ln\frac{1}{\chi_{\min}} - \frac{1}{2}\right],
\end{equation}
exhibiting the characteristic dependence on $g^2\beta$. In conductors, the dimensionless cutoff parameter $\chi_{\min} = \hbar/(2m v_F \Lambda)$ is determined by the conduction-electron mean free path $\Lambda \approx 50 a (T_m/T)$, where $a$ is the interatomic lattice spacing and $T_m$ is the melting temperature, causing the stopping power to increase at lower temperatures.
For bound electrons in non-conducting media, the calculation assumes $N$ to be the total density of bound electrons and replaces $\Lambda$ with the Bohr radius $a_0$, roughly corresponding to the effective ``mean free path'' of an atomic bound electron.
The resulting curve for silicon is shown in Fig.~\ref{fig:AK} (labeled ``$g = \pm 137\,e/2$"), together with the estimated overall uncertainty of $^{+100\%}_{-30\%}$.
According to the authors, this eddy-current derivation neglects dynamical interactions of the monopole with the electron's intrinsic magnetic moment, introducing an underestimation of up to $\sim 50\%$ of the total energy loss (which explains the above asymmetry in the uncertainty estimate).

\subsection{Application to NTDs}

This formalism for monopole energy losses was first applied to CR-39 by P.~B.~Price in \cite{Price1984}, assuming that the entire energy loss for monopoles with $\beta < 0.01$ contributes to the REL.
Lexan and Makrofol have a different chemical composition from CR-39 but contain the same elements (H, C, O), so the specific energy loss in this velocity range does not differ substantially from that of CR-39. The main difference lies in their mass densities ($\sim 1.31~\text{g/cm}^3$ for CR-39 versus $\sim 1.20~\text{g/cm}^3$ for Lexan/Makrofol).
In Fig.~2 of \cite{Price1984}, the REL scales as $\propto \beta$ between $3\times 10^{-4}$ and $10^{-2}$, and the effect of the coupling between the monopole magnetic field and the electron's intrinsic magnetic dipole moment was neglected.

The REL calculation in regions $B$ and $C$ of Fig.~\ref{fig:REL} was presented in \cite{Ogura1989} and, without major changes, in \cite{Derkaoui1999}.
It differs in two main respects from the original Ahlen--Kinoshita formulation \cite{AK1982} and Price's calculation \cite{Price1984}: first, a constant multiplicative factor of $4/3$ was introduced to account for the electron magnetic moment; second, for $3\times 10^{-4} < \beta < 10^{-3}$, energy losses were reduced by assuming a $4~\text{eV}$ energy gap following the unpublished note by D.~M.~Ritson \cite{Ritson1982}, which critically re-examined approximations used in \cite{AK1982}. This produces a visible dip in the REL curve in region $C$ of Fig.~\ref{fig:REL} for $g = g_D$.

However, a few months after the preprint \cite{Ritson1982}, in the proceedings of the Magnetic Monopole conference \cite{Ahlen1983}, Ahlen argued that Ritson's assumptions were invalid because he applied the Thomas--Fermi model to carbon---too light for such an approximation---while neglecting kinematic thresholds already included in the proton stopping power from which the monopole cross section was scaled. Thus, according to Ahlen, the drop in energy loss in segment $C$ is not physically motivated.
This remark was never considered in the evaluation of the REL in NTDs.

At lower speeds ($\beta < 10^{-3}$), the computation of energy-loss mechanisms of electric and magnetic charges uses different assumptions, requiring distinct descriptions based on nuclear stopping for nuclei and diamagnetic interactions for monopoles.

\section{Nuclear Stopping Power\label{sec:nuclear}}

\subsection{Nuclear Stopping Power for Electric Charges}

\begin{figure}[htb]
    \centering
    \includegraphics[width=0.99\linewidth]{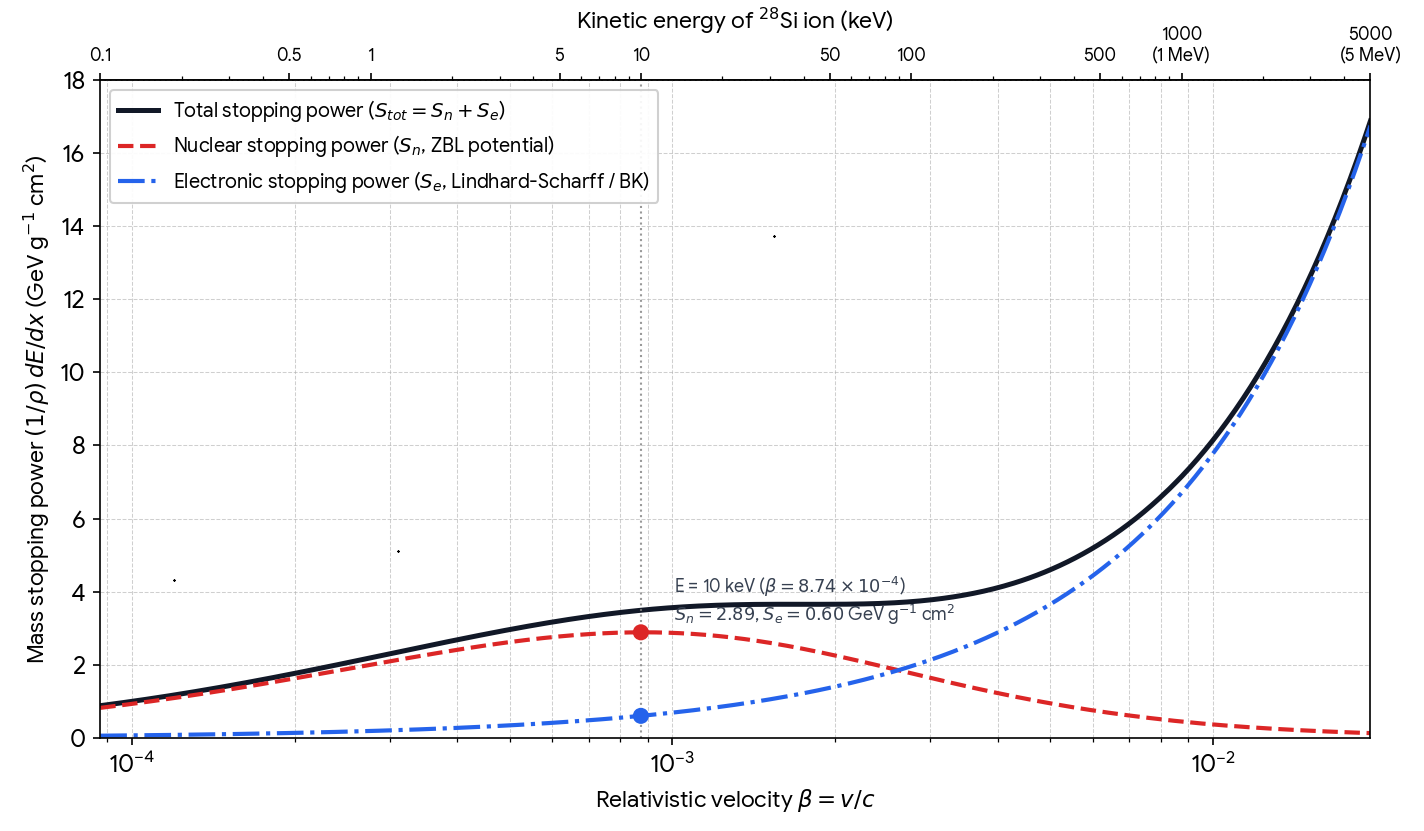}
    \caption{Electronic (dot-dashed line), nuclear (dashed line), and total (full line) stopping power of silicon nuclei in CR-39 versus kinetic energy (lower scale) and $\beta = v/c$ (upper scale). The nuclear stopping power is evaluated using the ZBL (Ziegler--Biersack--Littmark) model \cite{ZBL1985} as parameterized in TRIM.}
    \label{fig:SnSe}
\end{figure}

Figure~\ref{fig:SnSe} shows the relative contributions of electronic $S_e$ and nuclear $S_n$ stopping to the energy loss of Si nuclei in CR-39. Here, $S_n$ is calculated using the TRIM/SRIM (Transport and Range of Ions in Matter / Stopping and Range of Ions in Matter) code \cite{ZBL1985}, where $S_n(E)$ describes energy transfer from an incident ion to target nuclei via elastic, screened Coulomb collisions.

Whereas $S_e$ accounts for electron excitation and ionization,  $S_n$ governs momentum transfer to target atoms as a whole and dominates at low ion energies.
The interaction is modeled from incoming ions and target atoms via the ZBL universal screened Coulomb potential \cite{ZBL1985}. Integrating the differential elastic cross section over kinematically allowed energy transfers $T$ from $0$ to $T_{\max}$ gives
\begin{equation}
   S_n(E) = N \int_0^{T_{\max}} T \, \frac{\mathrm{d}\sigma(E,T)}{\mathrm{d}T} \, \mathrm{d}T,
\end{equation}
where $N$ is the target atomic number density and $\mathrm{d}\sigma/\mathrm{d}T$ is obtained from the ZBL potential. This potential arises from a statistical superposition of the undistorted electron densities of the projectile and target atoms, incorporating electrostatic repulsion, Pauli kinetic-energy increase, and exchange--correlation effects.

Because nuclear stopping depends on the screened nuclear and atomic electron structure rather than the initial projectile charge state, beams with different initial charges rapidly reach charge-state equilibrium in matter and exhibit essentially the same $S_n(E)$ curve at a given kinetic energy and mass.

\subsection{Sensitivities of NTDs to Nuclear Stopping Power}

For relativistic ions, the REL model based on electronic stopping $S_e$ has been well established experimentally. The first test of CR-39 sensitivity to nuclear stopping $S_n$ was reported in \cite{SnowdenIfft1992}, using American Acrylics CR-39 (Wilmington, Delaware) with dioctyl phthalate (DOP) additive\footnote{DOP is a plasticizer added to CR-39 to improve mechanical flexibility and prevent surface cloudiness during chemical etching, while also affecting bulk etch rate and track sensitivity.} and low-velocity ions ($200\text{--}400~\text{keV}$ $^{9}\text{Be}$ and $150\text{--}300~\text{keV}$ $^{28}\text{Si}$), covering $3\times 10^{-3} < \beta < 10^{-2}$ (see also Fig.~\ref{fig:SnSe}).

Because the range of these ions in CR-39 is of the order of $1\,\mu\text{m}$, a scanning electron microscope was required to measure the etched track depths. Assuming that etchable track formation is governed by a combined effective stopping power
\begin{equation}\label{eq:fSn}
    S_{\text{tot}} = S_e + f \cdot S_n,
\end{equation}
a fit to the measured detector response yielded $f = 0.2 \pm 0.1$, indicating that nuclear stopping is roughly $20\%$ as effective as electronic stopping in forming latent tracks in that particular material.

A significantly different result was later reported in \cite{Cecchini1996} for another CR-39 formulation (manufactured by Intercast Europe Co., Parma, Italy) using the same ions in a comparable $\beta$ range and the same method for measuring etched track parameters.
That study found that (at least for DOP-free CR-39), a single curve describes relativistic and low-velocity ion data in agreement with $f = 1.0$ in Eq.~\eqref{eq:fSn}.
The experimental results are summarized in Fig.~\ref{fig:BoCali}: the red data points show the response of Intercast CR-39 versus REL for highly relativistic ions, where $S_e \gg S_n$.
In this case, the track parameters were measured after standard chemical etching using optical microscopes.
Using TRIM, the authors estimated the nuclear stopping power $S_n$ fractions for low-energy ions.
The range in CR-39 of H, D, Be, and Si at $50\text{--}400~\text{keV}$ are of the order of $1\text{--}2\,\mu\text{m}$; for He at $6\text{--}10~\text{MeV}$, is $40\text{--}100\,\mu\text{m}$.
For low-energy ions, plastic replicas of the etch pits were analyzed with a scanning electron microscope. 

For H, D ($50\text{--}200~\text{keV}$), and He ($6\text{--}10~\text{MeV}$) ions, where calculated energy loss is dominated (more than $99\%$) by $S_e$, the reduced etch rate $p$ from replica measurements matches the expected REL, showing no bias from the replica method.
Agreement with the REL=$S_{tot}$  with a full contribution from nuclear stopping ($f = 1.0$),  was also found for Be ($100\text{--}400~\text{keV}$) where $S_n$ is about $10\%$ of the total, and Si ($200\text{--}400~\text{keV}$) where $S_n$ is $30\text{--}50\%$.
The measured REL for these low-energy ions, together with the estimated fraction of the $S_n$ in $S_{tot}$ is shown in Fig. \ref{fig:BoCali} (colored points). This work showed that $S_n$ is as effective as $S_e$ in track formation.
 
A third, independent study \cite{He1998} examined TASTRAK CR-39 (DOS)\footnote{DOS (dioctyl sebacate) is a plasticizer similar to DOP.} from Track Analysis System Ltd.\ (Bristol, England) and DOP-doped CR-39 from American Acrylics (Wilmington, Delaware), matching the material in \cite{SnowdenIfft1992}, using Si beams at $50$, $100$, $200$, and $400~\text{keV}$. Unlike the mentioned earlier studies, etch-pit geometries were measured with an atomic force microscope, yielding $f = 0.8$ for TASTRAK CR-39 and $f = 1.2$ for American Acrylics CR-39. 
Discrepancy with the measured $f=0.2$ for the same American Acrylics CR-39 was attributed to a possible measurement bias in \cite{SnowdenIfft1992}. 

That nuclear stopping is as effective as electronic stopping was also confirmed for Lexan \cite{Price1983}.
Detectors were exposed to Fe ions at $\beta = 10^{-3}$, where the expected nuclear and electronic stopping powers are $S_n = 3.4~\text{GeV}\,\text{cm}^2\,\text{g}^{-1}$ and $S_e = 0.3~\text{GeV}\,\text{cm}^2\,\text{g}^{-1}$, as well as to $70~\text{MeV/u}$ Fe ions, for which $S_n \simeq 0$ and $S_e = 3.4~\text{GeV}\,\text{cm}^2\,\text{g}^{-1}$.
The reduced etch rate $p$, sensitive to REL, was found to be the same for detectors exposed to either low-velocity or $70~\text{MeV/u}$ Fe ions. 
Consequently, it was concluded that nuclear stopping is as effective as electronic stopping ($f = 1.0$) in latent-track formation.

In recent years, experimental research into CR-39 has focused primarily on applied and methodological aspects rather than on new fundamental calibration campaigns at very low nuclear speeds. CR-39 is widely used for radon and neutron dosimetry \cite{Tommasino1986,Durrani1997}, and the recent literature focused on items such as the optimization of etching protocols and the use of converters to improve efficiency and reproducibility in the measurement of alpha particles and protons/recoil ions from neutrons.
The use of CR-39 in radon and neutron dosimetry might lead us to imagine a further verification of its sensitivity to low-beta particles. 
However, this use of CR-39 does not automatically guarantee its response in the low-velocity regime governed by $S_n$, as radon $\alpha$ dosimetry mainly involves particles with $\beta > 0.01$. 
See Appendix~\ref{app:radon} for further details.

\section{Monopoles Diamagnetic Interactions\label{sec:diamag}}

Ahlen and Kinoshita \cite{AK1982} noted that monopole--atom collisions are expected to dominate at very low velocities, by analogy with nuclear stopping for electrically charged particles. They gave a rough estimate of about $7\%$ relative to $S_e$ at $\beta = 10^{-3}$ for a Dirac monopole ($g_D$), increasing substantially at lower speeds but without quantitative statements. Because TRIM is built for electrically charged ions interacting via screened Coulomb repulsion between nuclei, it cannot be directly applied to monopoles.

For slow magnetic monopoles ($\beta \lesssim 10^{-3}$) in polymeric NTDs, the counterpart to nuclear stopping arises from the coupling of the monopole's magnetic field to the diamagnetic (or paramagnetic) response of carbon, oxygen, and hydrogen atoms.
In Price's original formulation \cite{Price1984} (detailed in Appendix~\ref{app:price_diamag}), evaluating elastic recoil from a repulsive diamagnetic potential on closed-shell C and O atoms
within the impulse approximation above the polymer bond-scission threshold ($T_{\min} = 12~\text{eV}$) produces a secondary peak of $\sim 400~\text{MeV}\,\text{cm}^2\,\text{g}^{-1}$ around $\beta \sim 10^{-4}$, down to a kinematic cutoff $\beta_{\min} \approx 2\text{--}3 \times 10^{-5}$, enabling etchable latent tracks. 

Independently, Bracci, Fiorentini, and Tripiccione ~\cite{Bracci1984} calculated peak values of $\mathrm{d}E/\mathrm{d}x \sim 400~\text{MeV}\,\text{cm}^2\,\text{g}^{-1}$ for paramagnetic collisions of monopoles in liquid hydrogen and $\sim 75~\text{MeV}\,\text{cm}^2\,\text{g}^{-1}$ for diamagnetic collisions in liquid helium. For H and He atoms bound in a solid, the corresponding peak values are much smaller once the minimum energy transfer required to break chemical bonds is taken into account.

A revised application of Price's model was presented in \cite{Ogura1989}, following the prescription of an unpublished---and difficult-to-access---PhD thesis by S.~Nakamura at the University of Tokyo. The same treatment is used in \cite{Derkaoui1999}, from which Fig.~\ref{fig:REL} is adapted.

Specifically, Nakamura criticized the \textit{impulse approximation} used in Price's model as inadequate at such low velocities, where atomic deflections during recoil are large.
Retaining Price's interaction potential, he evaluated the diamagnetic contribution via an exact classical-scattering calculation.
Consequently, the peak energy-loss rate around $\beta \simeq 10^{-4}$ is reduced by roughly a factor of two compared with Price's result, while the peak broadens and shifts toward slightly higher $\beta$.

This modified behavior corresponds to region~$D$ of the stopping-power curve shown in Fig.~\ref{fig:REL}, where $(\mathrm{d}E/\mathrm{d}x)_{\mathrm{diamag}}$ reaches a peak of $\sim 250~\text{MeV}\,\text{cm}^2\,\text{g}^{-1}$ around $\beta \approx 1.2 \times 10^{-4}$ for $g = g_D$ and shifts to higher $\beta$ for larger magnetic charges ($g = 2g_D, 3g_D$).
Additional details on the curves in region~$D$ are reported in Appendix~\ref{app:curveD}. 
More broadly, re-evaluating these low-velocity interactions with modern quantum-chemical/electronic-structure methods and classical or molecular-dynamics scattering simulations would help place the diamagnetic stopping curve on a firmer theoretical footing.

\section{Existing Limits on Monopoles using NTDs\label{sec:limits}}

\begin{figure} 
  \centering
  \includegraphics[width=0.78\textwidth]{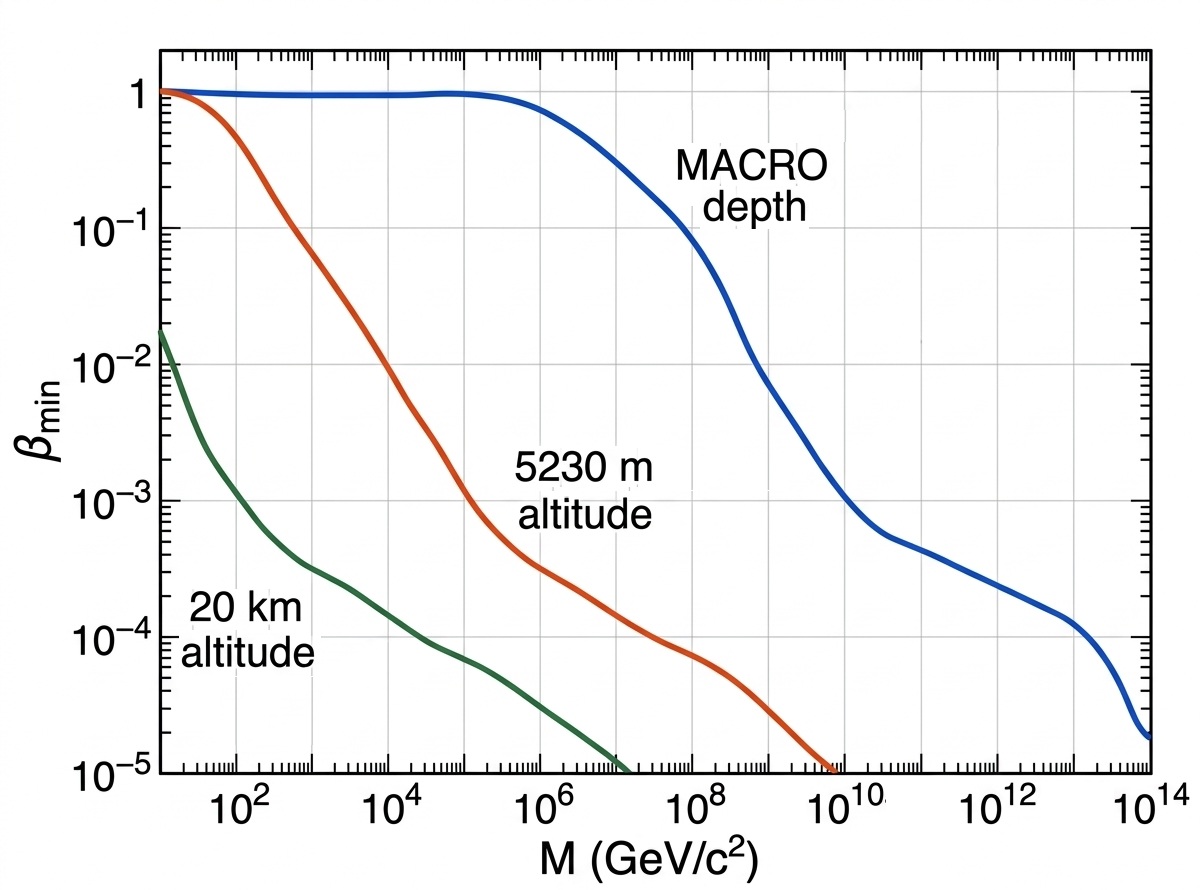}
  \caption{Accessible regions (above the lines) in the $(M,\beta)$ plane for monopoles with magnetic charge $g = g_{\mathrm{D}}$ coming from above for an experiment at altitudes of $20\text{ km}$ and $5230\text{ m}$, and for MACRO at the Gran Sasso Laboratory (average rock overburden of $3700\text{ m.w.e.}$).}\label{fig:MbetaL}
\end{figure}

The upper limits set by experiments on the flux of magnetic monopoles are expressed in terms of their velocity $\beta$, mass $M$, and magnetic charge $g$. 
Because a monopole must retain sufficient kinetic energy to traverse the overburden above the detector, at a given magnetic charge its arrival at the apparatus depends on both its mass and velocity.
Figure~\ref{fig:MbetaL} shows the minimum velocity $\beta_{\min}$ as a function of monopole mass required to reach altitudes of $5230\text{ m}$ (SLIM) and $20\text{ km}$, as well as the underground MACRO experiment \cite{MACRO2002}, at a depth of $\simeq 3700\text{ m.w.e.}$ 
At $\beta = 0.1$, only monopoles with $M \gtrsim 10^8\text{ GeV}/c^2$ can get to the MACRO depth, whereas monopoles with $M \gtrsim 10^3\text{ GeV}/c^2$ can reach the altitude of SLIM.

The $\mathrm{REL}$ vs.\ $\beta$ curves presented in Fig.~\ref{fig:REL} have been used as reference inputs for calculating flux upper limits (depending on the specific sensitivity of the NTDs employed) in the Ohya~\cite{Orito1991}, MACRO~\cite{Ambrosio2002}, and SLIM~\cite{Balestra2008} experiments. 
The geometrical condition required to produce a through-going etch-hole depends on the reduced etch rate $p$ (defined in Eq.~\ref{eq:p}) of the track and on the zenith angle $\theta$ of the incident particle.
The critical incident angle $\theta_{\mathrm{c}}$---the maximum detectable zenith angle is given by \cite{Doke1988}:
\begin{equation}\label{eq:cost}
\cos\theta_{\mathrm{c}} \simeq \frac{v_B}{v_T}\,\frac{D}{D - d}= \frac{1}{p}\,\frac{1}{1 - d/D},
\end{equation}
where $D$ is the initial sheet thickness and $d$ is the bulk thickness removed by etching.
The angle $\theta_{\mathrm{c}}$ depends on $p$ and $d/D$; consequently, inclined trajectories require a higher $\mathrm{REL}$ (and thus a larger $p$) than normally incident particles, progressively narrowing the angular acceptance near the detection threshold.
The geometric factor $S\Omega$ (in $\mathrm{cm}^2\,\mathrm{sr}$) of an NTD array for an isotropic flux of cosmic monopoles is then given by
\begin{equation}
S\Omega = \int_0^{\theta_{\mathrm{c}}} 4\pi S \sin\theta \cos\theta \, d\theta = \pi S \left(1-\cos^2\theta_{\mathrm{c}}\right),
\end{equation}
where $S$ is the total area of the plastic detector and $\Omega$ is the effective solid angle within which incident particles are registered. 
Once the experimental detector response $p(\mathrm{REL})$ and the theoretical $\mathrm{REL}(\beta)$ curve are established, the geometrical factor $S\Omega(\beta)$---and hence the flux upper limit in the absence of candidate events---can be evaluated across the entire velocity spectrum.

Early nuclear-track detector arrays deployed at sea level set an overall flux limit of about $5.2 \times 10^{-15}\text{ cm}^{-2}\text{ s}^{-1}\text{ sr}^{-1}$~\cite{Doke1983} for $0.03<\beta<0.2$ and GUT masses.
To suppress cosmic-ray backgrounds and achieve larger exposures, subsequent arrays were installed underground, most notably the $2000\text{ m}^2$ CR-39 array operated for $2.1\text{ years}$ at the Ohya mine near Tokyo~\cite{Orito1991} (yielding a flux limit of $3.2 \times 10^{-16}\text{ cm}^{-2}\text{ s}^{-1}\text{ sr}^{-1}$) and the MACRO experiment~\cite{Ambrosio2002}, whose NTD subdetector ($845\text{ m}^2$ of CR-39 analyzed, with exposure of $9.5\text{ years}$) set a limit of $1.5 \times 10^{-16}\text{ cm}^{-2}\text{ s}^{-1}\text{ sr}^{-1}$ under full acceptance.

\begin{figure} 
  \centering
  \includegraphics[width=0.78\textwidth]{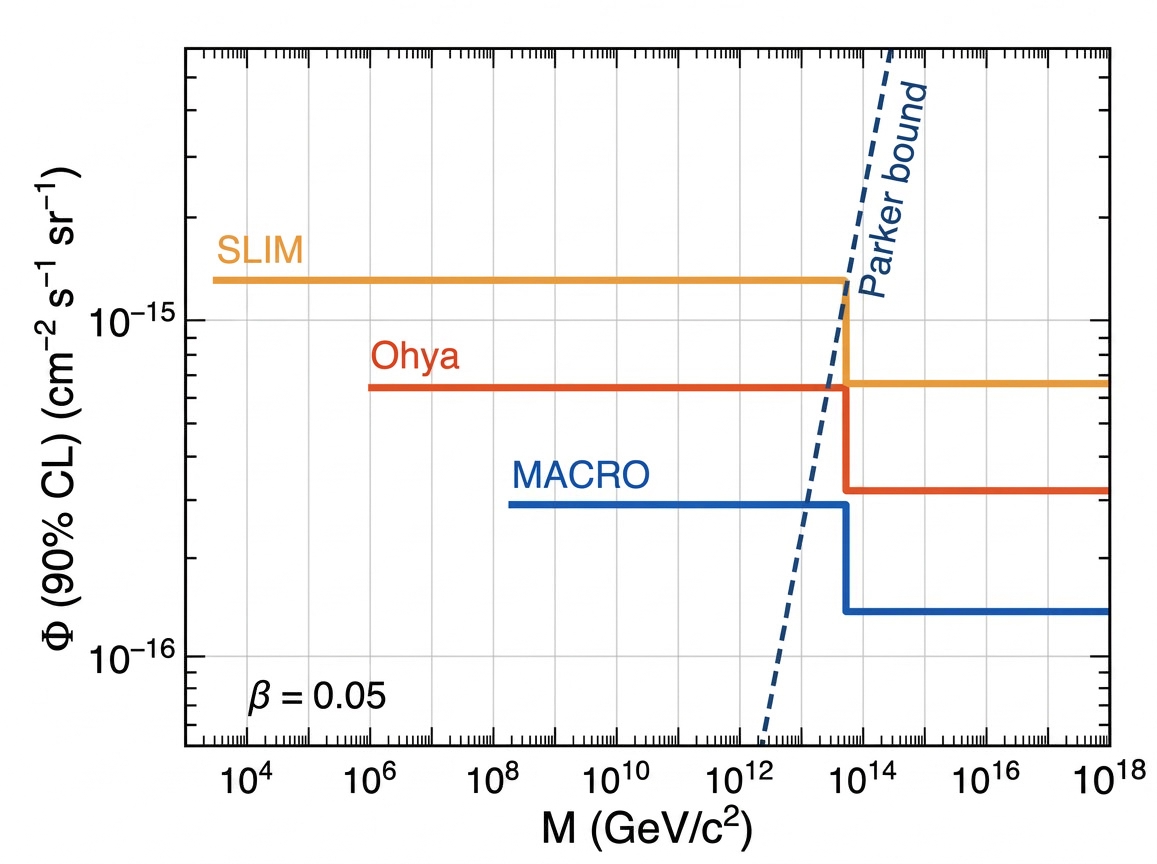}
  \caption{Upper limits ($90\%$ C.L.) on the magnetic monopole flux ($g=g_D$ ) as a function of mass $M$ for velocity $\beta = 0.05$ as set by MACRO~\cite{Ambrosio2002}, Ohya~\cite{Orito1991}, and SLIM~\cite{Balestra2008}.}\label{fig:MbetaR}
\end{figure}

Figure~\ref{fig:MbetaR} displays the $90\%$ C.L.\ upper limits on the monopole flux set by Ohya, MACRO, and SLIM ($400\text{ m}^2$ of NTDs), as a function of mass at $\beta = 0.05$ and for $g=g_D$, together with the Parker bound. 
Each curve exhibits a step around $M \sim 5\text{--}8 \times 10^{13}\text{ GeV}/c^2$: below this mass, monopoles at $\beta = 0.05$ lack the energy needed to cross the entire Earth and are only detected from the upper hemisphere (downgoing trajectories), resulting in a flux upper limit higher by a factor of about two compared with the penetrating regime at higher masses, where full-sphere acceptance applies.
Recently, a detailed analysis of monopole acceleration in galactic magnetic fields and intergalactic space enabled a recasting of experimental flux limits in the $(M, \beta)$ parameter space~\cite{Perri2025}, leading to less stringent bounds in the corresponding regions.

\begin{figure}
    \centering
    \includegraphics[width=0.85\linewidth]{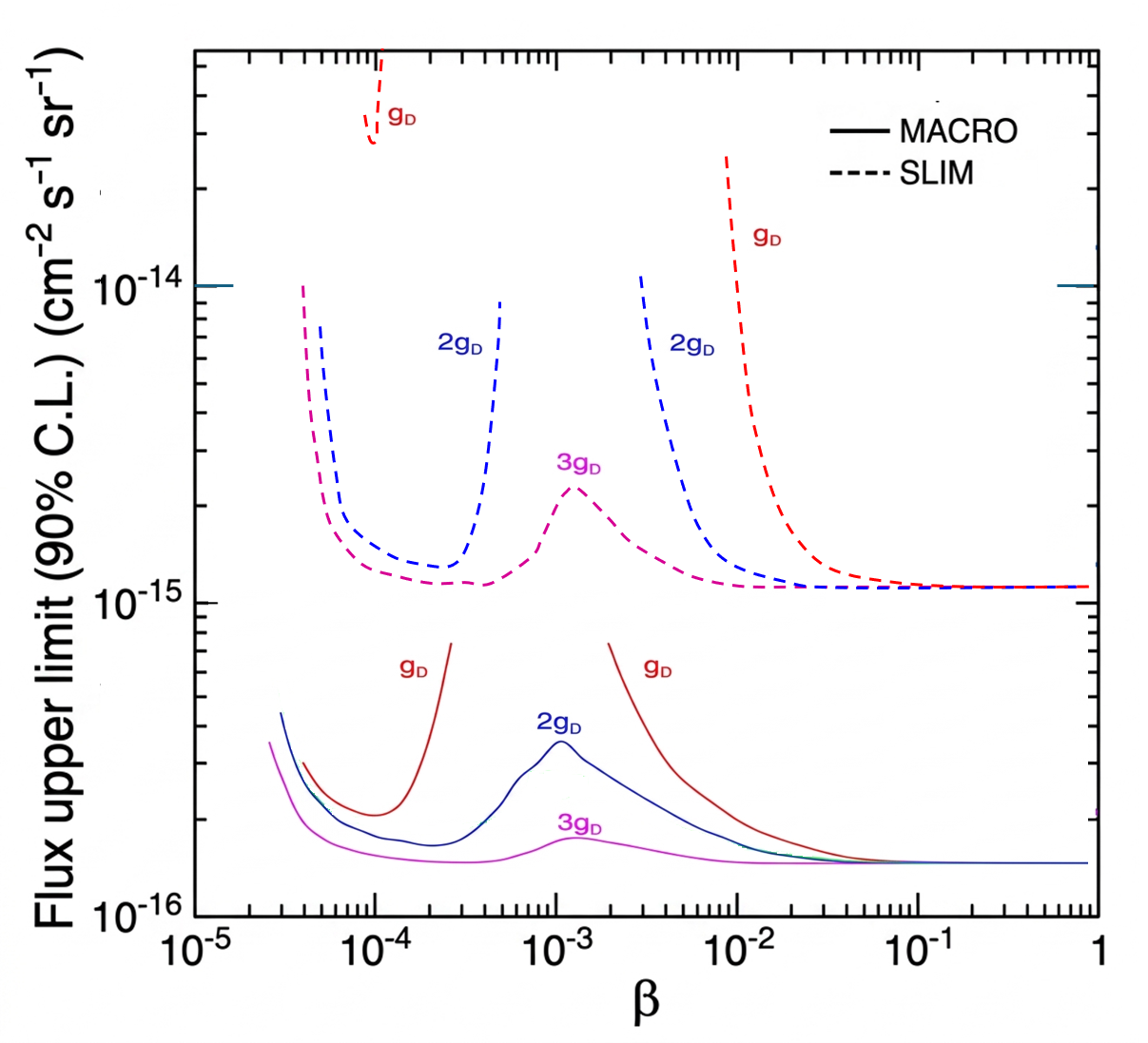}
    \caption{Upper limits ($90\%$ C.L.) for an isotropic flux of magnetic monopoles obtained with the CR-39 subdetector of the MACRO experiment at the Gran Sasso underground laboratory  (solid lines) plotted vs.\ $\beta$ for magnetic charges $g = g_{\mathrm{D}}, 2g_{\mathrm{D}}, 3g_{\mathrm{D}}$~\cite{GG2003}. The dashed lines show the corresponding upper limits for a downgoing flux of monopoles in the SLIM apparatus~\cite{Balestra2008}, located at the high-altitude  Chacaltaya site. As shown in Fig.~\ref{fig:MbetaR}, the limits for the two experiments apply to different monopole mass ranges.}
    \label{fig:M+S}
\end{figure}

The flux upper limits as a function of the velocity for MACRO and SLIM experiments is shown in Fig. \ref{fig:M+S}.
The differences between the MACRO and SLIM flux upper limits for $\beta \gtrsim 0.05$ are accounted for by a factor of $2$ arising from the solid-angle acceptance---reflecting the different accessible mass regimes, since an isotropic flux ($4\pi$ acceptance) was assumed for MACRO whereas only a single hemisphere (downgoing monopoles) was considered for SLIM---together with an effective area more than a factor of $2$ larger and an exposure time roughly $2.5$ times longer for MACRO.

Although both experiments employed the same CR-39 polymer, a marked difference appears around $\beta \sim 10^{-3}$ due to distinct etching procedures driven by their very different radiation environments.
While an underground facility such as Gran Sasso is shielded by rock overburden from the hadronic and nucleonic components of secondary cosmic rays, a high-altitude site like Chacaltaya is exposed to a much stronger atmospheric cosmic-ray background. 
In particular, at the SLIM site the absolute neutron flux was measured to be $(1.7 \pm 0.8) \times 10^{-2}\text{ cm}^{-2}\text{ s}^{-1}$~\cite{Balestra2008}, about four orders of magnitude higher than that measured in the Gran Sasso underground halls. 
Suppressing neutron-induced background tracks in CR-39 for SLIM required dedicated etching protocols---based mainly on adding ethyl alcohol to the etching solutions---which reduce background track density and improve surface optical transparency.
From a chemical-etching standpoint, the presence of alcohol modifies the polymer dissolution kinetics by increasing the bulk etch rate $v_{\mathrm{B}}$ relative to the track etch rate $v_{\mathrm{T}}$, thereby lowering the reduced etch-rate ratio $p = v_{\mathrm{T}}/v_{\mathrm{B}}$ and shifting the effective detection threshold toward higher $\mathrm{REL}$ values.

Specifically, the nominal $\mathrm{REL}$ threshold was about $240\text{ MeV}\text{ cm}^2/\text{g}$ for SLIM, compared to $\sim 50\text{ MeV}\text{ cm}^2/\text{g}$ for MACRO. 
As shown in Fig.~\ref{fig:REL}, with MACRO's lower threshold---at least near vertical incidence---monopoles with $g = 2g_{\mathrm{D}}$ remain above threshold across the entire $\beta$ range, whereas for SLIM's higher threshold the curve drops below $\sim 240\text{ MeV}\text{ cm}^2/\text{g}$ in the region around $\beta \sim 10^{-3}$ (roughly $5 \times 10^{-4} \lesssim \beta \lesssim 2 \times 10^{-3}$), leading to a loss of sensitivity there. 
Likewise, for $g = g_{\mathrm{D}}$ the sub-threshold $\beta$ interval is substantially wider for SLIM than for MACRO, whereas for $g = 3g_{\mathrm{D}}$ the curve stays well above the CR-39 threshold across the full $\beta$ range.

As noted in the preceding sections, however, theoretical uncertainties in energy-loss calculations at $\beta < 10^{-2}$ are significant.
An underestimation of $\mathrm{REL}$ by a factor of $2$---consistent with the uncertainty band shown in Fig.~\ref{fig:AK}---would shift the effective response so that $g = 2g_{\mathrm{D}}$ searches become accessible across all $\beta$ values also in the case of SLIM; conversely, an overestimation by a factor of $2$ at $\beta < 10^{-3}$ would limit sensitivity in that region essentially to charges $g \ge 3g_{\mathrm{D}}$.

\section{Conclusions\label{sec:conc}}

Theoretical models employed in the literature to describe magnetic monopole energy-loss mechanisms as a function of velocity $\beta$ for magnetic charges $g = g_D$, $2g_D$, and $3g_D$ are summarized, with the aim of discussing the response curves used to characterize nuclear track detectors.
These models rely on electromagnetic duality and analogies with electrically charged particles. 
For conventional low-energy ions, the Restricted Energy Loss (REL) model has been experimentally validated down to $\beta \sim 3\times 10^{-3}$, accurately reproducing data in NTDs such as CR-39 and Lexan. 
However, in the intermediate velocity interval $10^{-3} \lesssim \beta \lesssim 10^{-1}$, extrapolating energy-loss models to magnetic monopoles relies on approximations that introduce non-negligible theoretical uncertainties.

At lower velocities ($\beta < 10^{-3}$), the diamagnetic interaction between monopoles and target atoms has been evaluated using semiclassical methods based on a qualitatively constructed repulsive potential. Two distinct treatments of the resulting energy loss in CR-39 differ by roughly a factor of two around the peak. Moreover, by extrapolating high-velocity observations on CR-39 and Lexan to lower energies, it is commonly assumed---without direct experimental verification---that the full stopping power in this regime contributes to the REL, and hence to the formation of an etchable latent track.

Based on the stopping-power curves shown in Fig.~\ref{fig:REL}, and assuming a conservative CR-39 detection threshold of $\text{REL}_{\min} = 100~\text{MeV}\,\text{cm}^2\,\text{g}^{-1}$, Dirac monopoles ($g = g_D$) can be detected for $\beta \gtrsim 4 \times 10^{-3}$ and, potentially, within a narrow velocity window around $\beta \approx 10^{-4}$. Monopoles with $g \ge 2g_D$, by contrast, exceed this threshold across the entire velocity range above $\beta_{\text{esc}} \simeq 3.7 \times 10^{-5}$. In Lexan, assuming a detection threshold of $\text{REL}_{\min} = 2500~\text{MeV}\,\text{cm}^2\,\text{g}^{-1}$, monopoles can be observed for $\beta \gtrsim 0.1$ if $g = g_D$, $\beta \gtrsim 2 \times 10^{-2}$ if $g = 2g_D$, and $\beta \gtrsim 10^{-2}$ if $g = 3g_D$.

Because overburden at sea level or underground absorbs lower-mass cosmic monopoles, different experimental strategies must be used if the research focus on intermediate mass monopoles. 
Detectors placed on balloons have a geometrical acceptance too small to achieve a significant detection probability. Thus, arrays were deployed at high mountain altitudes; in particular, the SLIM experiment at Mt.\ Chacaltaya ($5230\text{ m}$ a.s.l.) achieved a flux limit of $1.3 \times 10^{-15}\text{ cm}^{-2}\text{ s}^{-1}\text{ sr}^{-1}$ in the range $0.03 < \beta < 1$ over $2\pi$ sr~\cite{Balestra2008}, whereas deep underground searches such as MACRO and Ohya reached stronger flux limits ($\sim 1.5\text{--}3.2 \times 10^{-16}\text{ cm}^{-2}\text{ s}^{-1}\text{ sr}^{-1}$) for heavier, penetrating monopoles under wider acceptance and larger exposures.

Looking ahead, next-generation large-area initiatives aim to scale up polymeric track-etch arrays at high elevation to extend sensitivity to relic magnetic monopoles.
As shown throughout this review, most theoretical calculations of monopole energy loss in NTDs date back more than four decades and often rely on drastic approximations dictated by the computational tools of that era; in some velocity regimes, predictions have not been updated to incorporate criticisms raised in later studies. 
A comprehensive theoretical revision---leveraging modern electronic-structure and scattering/transport calculation techniques---is therefore warranted to refine stopping-power predictions. 
Overall, theoretical uncertainties on the stopping power for magnetic monopoles at $\beta < 0.1$ remain substantial, on the order of $30\text{--}50\%$, and increase further toward lower $\beta$.
From the experimental aspects, an accurate characterization of the neutron and secondary cosmic-ray background is essential, together with a careful choice of dopants and etching procedures to keep the $\mathrm{REL}$ threshold as low as possible while preserving adequate track-to-background discrimination.

\newpage
\appendix
\section{Appendix: Range of velocities in Radon or Neutron dosimetry\label{app:radon}}
The primary decay of $^{222}\mathrm{Rn}$ into $^{218}\mathrm{Po}$ emits $\alpha$ particles with kinetic energy around $5.5\text{ MeV}$ ($\beta \approx 0.054$). In air or diffusion chambers, CR-39 also registers $\alpha$ particles from short-lived progeny, notably $^{218}\mathrm{Po}$ ($\approx 6.0\text{ MeV}$) and $^{214}\mathrm{Po}$ ($\approx 7.7\text{ MeV}$, or $\beta \approx 0.064$), while $^{220}\mathrm{Rn}$ (thoron) and its daughters span comparable multi-MeV energies ($\approx 6.3\text{--}8.8\text{ MeV}$). Because of energy loss and straggling across air, filters, or chamber walls, the energy spectrum incident on the CR-39 surface is broadened down to sub-MeV energies (hundreds of keV or below).

For these $^{4}\mathrm{He}$ in CR-39, electronic stopping $S_e$ still dominates over nuclear stopping $S_n$ across the MeV range and down into the sub-MeV region. The {Bragg peak} is around a few hundred keV ($\sim 0.5\text{--}1\text{ MeV}$, $\beta \approx 0.015\text{--}0.023$). Thus, $S_n$ is negligible at radon emission energies and only significantly contributes at much lower energies, typically a few keV for $^{4}\mathrm{He}$.

In neutron dosimetry with CR-39, track registration relies primarily on secondary charged particles produced in the detector or in an adjacent radiator or converter---mainly recoil protons from elastic scattering on hydrogen and, to a lesser extent, light recoil ions such as $\mathrm{C}$ and $\mathrm{O}$ nuclei. Although low-energy recoil nuclei can reach small velocities where nuclear stopping becomes non-negligible, standard neutron dosimetry is optimized around proton and recoil kinematics and etching thresholds designed for routine dose monitoring rather than dedicated low-velocity heavy-ion response. Consequently, the use of CR-39 for radon (or neutron) dosimetry does not automatically guarantee its response in the low-velocity regime governed by $S_n$, as radon $\alpha$ dosimetry mainly involves particles with $\beta > 0.01$ and neutron dosimetry does not substitute for a targeted calibration with slow heavy ions.

\section{Appendix: Diamagnetic energy-loss model\label{app:price_diamag}}

A free, very slow monopole is nearly at rest and exerts forces on atoms through magnetic interactions with moving atomic electrons. 
In the model developed by P.B. Price \cite{Price1984}, energy transfers to H atoms in NTDs were neglected compared with transfers to C and O atoms, considering only the repulsive diamagnetic interaction between closed-shell atoms (with no unpaired electrons) and the monopole.

Calculating the stopping power $\mathrm{d}E/\mathrm{d}x$ first requires the force derived from the repulsive potential. 
For $R > 0.3~\text{\AA}$, the standard expression for the diamagnetic energy increase of a spherically symmetric atom in a magnetic field $B = g/R^2$ is
\begin{equation}\label{eq:Vr1}
    V(R) = \frac{Z e^2 B^2 \langle r^2 \rangle}{12m_e} = \frac{Z e^2 g^2 \langle r^2 \rangle}{12m_e R^4} = \frac{0.64~\text{eV}}{R^4} \quad (R\text{ in \AA}),
\end{equation}
obtained by inserting the average atomic number $Z = 6.6$ for the C and O constituents of CR-39 and $\langle r^2 \rangle = 0.6~\text{\AA}^2$ (inferred from diamagnetic susceptibility measurements across many elements). 
To interpolate at shorter distances, it is necessary to estimate the maximum repulsive potential $V(0)$, defined as the energy shift of an atom when a Dirac monopole is located at its nucleus ($R = 0$).
Price evaluated $V(0)$ for C and O atoms in CR-39 using three complementary approaches:

\begin{enumerate}
    \item \textit{First-order diamagnetic perturbation:} Evaluating the diamagnetic energy shift with Hartree--Fock electronic charge distributions yields $450~\text{eV}$ for C and $600~\text{eV}$ for O as upper bounds, since the strong magnetic field pushes the electronic charge distribution outward.
    \item \textit{Hydrogenic $1s$ level splitting:} Classifying $1s$ states by the eigenvalue $m_j$ of $J_z$ (the projection of total angular momentum along the monopole--nucleus axis), the $m_j = 0$ level remains unshifted while $m_j = -1$ increases by $Z^2 e^4 m / 4$. Neglecting $2s$ and $2p$ electrons gives total shifts of $245~\text{eV}$ for C and $435~\text{eV}$ for O.
    \item \textit{Effective-$Z$ shell model:} Using eigenvalues and degeneracies for a monopole at the center of a hydrogenic atom with shell-dependent effective nuclear charges (to account for screening), comparison with isolated-atom total electronic energies gives shifts of $200~\text{eV}$ for C and $360~\text{eV}$ for O.
\end{enumerate}
Based on these estimates for C and O in CR-39, Price adopted $V(0) = 300~\text{eV}$ at $R = 0$, noting that an uncertainty of $\pm 100~\text{eV}$ does not significantly affect the final results.
For distances $0<R<0.3~\text{\AA}$, the empirical expression
\begin{equation}\label{eq:Vr2}
    V(R) = (300~\text{eV}) \exp(-4.45\,R) \quad (R\text{ in \AA})
\end{equation}
was introduced to interpolate between $300~\text{eV}$ at $R = 0$ and Eq.~\eqref{eq:Vr1} at $R = 0.3~\text{\AA}$.

To obtain $(\mathrm{d}E/\mathrm{d}x)$, the force was first computed as the negative gradient of the repulsive potential. Then, the momentum transferred from the monopole to the whole atom was evaluated as a function of impact parameter $b$ within the impulse approximation, and the energy loss per unit path length was obtained by integrating over $b$ from $b_{\min}$ to $b_{\max}$. The lower limit $b_{\min}$ is set by the maximum kinematic energy transfer $T_{\max} = 2 M c^2 \beta^2$, whereas the upper limit $b_{\max}$ is determined by the minimum energy transfer required to break polymer chemical bonds, taken as $T_{\min} = 12~\text{eV}$ for both C and O. The corresponding minimum detectable velocity, from $T_{\min} = 2 M c^2 \beta_{\min}^2$, is roughly $\beta_{\min} \approx 2.0\text{ (or }2.3)\times 10^{-5}$ for oxygen (carbon).

\section{Appendix: The curve of region D\label{app:curveD}}

In region~$D$ of Fig.~\ref{fig:REL}, the diamagnetic stopping-power peak shifts progressively toward slightly higher velocities as the magnetic charge increases---moving from $\beta_{\text{peak}} \approx 1.2 \times 10^{-4}$ for $g = g_D$ to $\approx 2.5 \times 10^{-4}$ for $g = 2g_D$ and $\approx 4 \times 10^{-4}$ for $g = 3g_D$ \cite{Derkaoui1999}.
This behavior reflects the $g^2$ scaling of the repulsive diamagnetic interaction potential in Eq.~\eqref{eq:Vr1},
\[
V(R; g) = \left(\frac{g}{g_D}\right)^2 V(R; g_D),
\]
which raises the central potential barrier by factors of $4$ and $9$ for $2g_D$ and $3g_D$, respectively (from $V(0) \approx 300~\text{eV}$ for $g_D$ to $\approx 1200~\text{eV}$ and $\approx 2700~\text{eV}$).
In an elastic collision between a heavy monopole ($M_{\text{mono}} \gg M$) and a target atom of mass $M$, energy loss is maximized when the relative center-of-mass kinetic energy, $E_{\text{cm}} = \frac{1}{2} M c^2 \beta^2$, becomes comparable to the characteristic repulsive potential scale so that large-angle deflections occur over a broad range of impact parameters.

At lower speeds, $E_{\text{cm}}$ lies well below the central barrier, so the distance of closest approach remains large (except for nearly head-on collisions) and the monopole samples only the outer tail of $V(R)$, where the force is weak and few collisions exceed the bond-breaking threshold $T_{\min} \approx 12~\text{eV}$.
Conversely, at higher speeds ($\beta \gg 10^{-4}$), the shorter interaction time reduces the transverse momentum impulse ($\Delta p \propto g^2 / \beta$) and the resulting atomic recoil energy ($T \propto g^4 / \beta^2$) drops below $T_{\min}$.

Matching the relative kinetic energy ($\propto \beta^2$) to the stronger repulsive barrier ($\propto g^2$) therefore shifts $\beta_{\text{peak}}$ upward with increasing $g$.
By contrast, the sharp low-velocity cutoff on the left edge of region~$D$ ($\beta_{\min} \approx 2\text{--}3 \times 10^{-5}$) remains independent of $g$, since the absolute kinematic threshold $T_{\max} = 2 M c^2 \beta_{\min}^2 = T_{\min}$ is fixed solely by the target atomic mass $M$ and the chemical bond-scission energy $T_{\min}$.

\end{document}